\documentclass[pdflatex,sn-basic, iicol, Numbered]{sn-jnl}

\usepackage{graphicx}%
\usepackage{multirow}%
\usepackage{amsmath,amssymb,amsfonts}%
\usepackage{amsthm}%
\usepackage{mathrsfs}%
\usepackage[title]{appendix}%
\usepackage{xcolor}%
\usepackage{textcomp}%
\usepackage{manyfoot}%
\usepackage{booktabs}%
\usepackage{algorithm}%
\usepackage{algorithmicx}%
\usepackage{algpseudocode}%
\usepackage{listings}%
\usepackage{mathtools}
\DeclarePairedDelimiter{\abs}{\lvert}{\rvert}

\usepackage{csquotes}
\usepackage{siunitx}
\usepackage{tabularx}
\usepackage{enumitem}

\usepackage{acro}
\usepackage{pdfcomment}
\acsetup{pdfcomments/use=true}
\DeclareAcronym{AMR}{short=AMR, long=active magnetic regenerator, pdfcomment=active magnetic regenerator}
\DeclareAcronym{MCM}{short=MCM, long=magnetocaloric material, pdfcomment=magnetocaloric material}
\DeclareAcronym{MCE}{short=MCE, long=magnetocaloric effect, pdfcomment=magnetocaloric effect}
\DeclareAcronym{BVP}{short=BVP, long=boundary value problem, pdfcomment=boundary value problem}
\DeclareAcronym{PM}{short=PM, long=permanent magnet, pdfcomment=permanent magnet}
\DeclareAcronym{IVP}{short=IVP, long=initial value problem, pdfcomment=initial value problem}
\DeclareAcronym{CHEX}{short=CHEX, long=cold heat exchanger, pdfcomment=cold heat exchanger}
\DeclareAcronym{HHEX}{short=HHEX, long=hot heat exchanger, pdfcomment=hot heat exchanger}
\DeclareAcronym{PDE}{short=PDE, long=partial differential equation, pdfcomment=partial differential equation}
\DeclareAcronym{ODE}{short=ODE, long=ordinary differential equation, pdfcomment=ordinary differential equation}
\DeclareAcronym{CP}{short=CP, long=cooling power, pdfcomment=cooling power}
\DeclareAcronym{COP}{short=COP, long=coefficient of performance, pdfcomment=coefficient of performance}
\DeclareAcronym{QOI}{short=QOI, long=quantity of interest, pdfcomment=quantity of interest, long-plural-form=quantities of interest}
\DeclareAcronym{DOF}{short=DOF, long=degree of freedom, pdfcomment=degree of freedom, long-plural-form=degrees of freedom}
\DeclareAcronym{IGA}{short=IGA, long=isogeometric analysis, pdfcomment=isogeometric analysis}
\DeclareAcronym{NURBS}{short=NURBS, long=non-uniform rational B-splines, pdfcomment=non-uniform rational B-splines}

\newcommand{\diff}{\mathrm{d}}
\newcommand{\dxdy}[2]{\frac{\diff{}#1}{\diff{}#2}}
\newcommand{\ddxdyp}[2]{\frac{\partial^2#1}{\partial{}#2^2}}
\newcommand{\ddxdydzp}[3]{\frac{\partial^2#1}{\partial#2\partial#3}} 
\newcommand{\dxdyp}[2]{\frac{\partial#1}{\partial#2}}
\newcommand{\dxdypara}[2]{\frac{\eth#1}{\eth#2}}

\newcommand{\mr}[1]{\mathrm{#1}}
\newcommand{\bb}[1]{\mathbf{#1}}
\newcommand{\adj}{\pmb{\lambda}^\top}
\newcommand{\rholin}{\tilde{\rho}_\mr{s}}

\newcommand{\cop}{\Xi}
\newcommand{\cp}{\mathcal{P}_\mathrm{cool}}
\newcommand{\Pmag}{\mathcal{P}_\mathrm{mag}}
\newcommand{\Ppump}{\mathcal{P}_\mathrm{pump}}

\newcommand{\funarg}[1]{{\left(#1\right)}}

\newcommand{\matlab}{MATLAB\textsuperscript{\tiny\textregistered}}

\newcommand{\nicedxdyp}[2]{\partial_{#2} #1}
\newcommand{\nicedxdypara}[2]{\eth_{#2} #1}
\newcommand{\nicedxdy}[2]{\diff_{#2} #1}

\begin{document}

\title{Multiphysics Optimization for Magnetic Refrigeration -- Part~1: Coupled Model and Derivatives for the Active Magnetic Regenerator}

\author*[1, 3]{\fnm{Boian} \sur{Balouchev}}\email{boian.balouchev@tu-darmstadt.de}
\author[2, 3]{\fnm{Yusuf T.} \sur{Elbadry}}

\author[1, 3]{\fnm{Melina} \sur{Merkel}}
\author[4]{\fnm{Klaus} \sur{Roppert}}

\author[2, 3]{\fnm{Oliver} \sur{Weeger}}
\author[1, 3]{\fnm{Sebastian} \sur{Sch\"ops}}

\affil*[1]{\orgdiv{Computational Electromagnetics}, \orgname{TU Darmstadt}, \orgaddress{\street{Schlo\ss{}gartenstra\ss{}e 8}, \city{Darmstadt}, \postcode{64289}, \country{Germany}}}

\affil[2]{\orgdiv{Cyber-Physical Simulation}, \orgname{TU Darmstadt}, \orgaddress{\street{Dolivostra\ss{}e 15}, \city{Darmstadt}, \postcode{64293}, \country{Germany}}}

\affil[3]{\orgdiv{Graduate School CE}, \orgname{TU Darmstadt}, \orgaddress{\street{Dolivostra\ss{}e 15}, \city{Darmstadt}, \postcode{64293}, \country{Germany}}} 

\affil[4]{\orgdiv{Institute of Fundamentals and Theory in Electrical Engineering}, \orgname{TU Graz}, \orgaddress{\street{Inffeldgasse 18/I}, \city{Graz}, \postcode{8010}, \country{Austria}}} 

\abstract{Magnetic refrigeration is based on the magnetocaloric effect, which describes the temperature increase or decrease of a material upon magnetization or demagnetization.
In practice, the magnetocaloric material is arranged as an active magnetic regenerator (AMR), an elongated porous structure through which a heat-exchange fluid flows.
A rotating permanent magnet assembly produces a periodically changing magnetic field that drives the AMR.
This work presents a multiphysics model which couples a magnetic simulation to an AMR simulation.
It can be used to optimize the magnet geometry directly with respect to the machine's performance metrics, such as cooling power.
The magnetic simulation uses isogeometric analysis, and explicitly accounts for the nonlinear magnetic properties of the AMRs and the rotation of the magnets.
The AMR model is semi-discretized with finite volumes to yield a time-periodic ordinary differential equation.
This is solved using the shooting method to efficiently obtain the steady state.
Additionally, the adjoint method for time-periodic problems is used to compute the derivatives of the performance metrics with respect to the parameters of the magnet geometry.
To make this possible, the magnetocaloric material data is formulated in a way which ensures sufficient differentiability, based on the mean-field model.
The model is thoroughly verified, and its merits are demonstrated on a simple optimization example.
Part~2 of this two-part contribution elaborates on the application of the multiphysics simulation to the multi-objective optimization of a magnetocaloric cooling device to obtain a practical design.

\vspace{1em}
This document is a preprint of an article submitted to Engineering with Computers.
\clearpage

\vspace{1em}
\textbf{Article Highlights}
\par\hspace*{1em}\textbullet~A coupled model for a magnetocaloric cooling assembly is presented.
\par\hspace*{1em}\textbullet~It allows gradient-based optimization of the magnetic field source directly for cooling performance.
\par\hspace*{1em}\textbullet~This is enabled by a fast active magnetic regenerator simulation that also computes gradients of its outputs.
}


\maketitle

\section{Introduction}\label{sec:1}
\begin{figure}[t]
    \centering
    \includegraphics{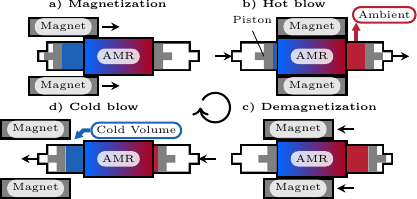}
    \caption{Schematic of the \acs{AMR} operation cycle.
        It consists of four phases, characterized by the timing of the change in magnetization and the fluid flow.
        Figure based on~\citep{Kitanovski_2015aa}}
    \label{fig:AMR_operation}
\end{figure}
Magnetocaloric cooling is an emerging technology for refrigeration at room temperature~\citep{Kitanovski_2020aa}.
It is based on the \ac{MCE}, which describes the change in temperature that certain ferromagnetic materials exhibit upon magnetization and demagnetization~\citep{Kitanovski_2015aa}.

Two central components of a practical device are the \ac{AMR} and a magnetic field source.
The \ac{AMR} is an elongated, porous structure, made up of \acf{MCM}.
It is perfused by a heat-exchange fluid, which is pumped back and forth in the axial direction and transports heat in and out of the \ac{AMR}.
The operating cycle comprises four phases, as illustrated in Fig.~\ref{fig:AMR_operation}:
\begin{enumerate}[label=(\alph*)]
    \item \textit{Magnetization}: The \ac{MCM} is magnetized, heating up due to the \ac{MCE}.
    \item \textit{Hot blow}: Fluid is pumped towards the hot side, where it leaves the \ac{AMR} at an elevated temperature and rejects heat to the ambient through a heat exchanger.
    \item \textit{Demagnetization}: The \ac{MCM} is demagnetized and cools down.
    \item \textit{Cold blow}: Fluid is pumped towards the cold side, where it absorbs heat from the cooled volume through the \ac{CHEX}.
\end{enumerate}

This cyclical operation leads to the build-up of a temperature gradient along the \ac{AMR}.
In this way, the temperature span at which the system operates can be increased above the temperature change that the \ac{MCM} exhibits upon (adiabatic) magnetization, which is generally too low for direct use in refrigeration devices~\citep{Kitanovski_2015aa}. 

\begin{figure}
    \centering
    \includegraphics{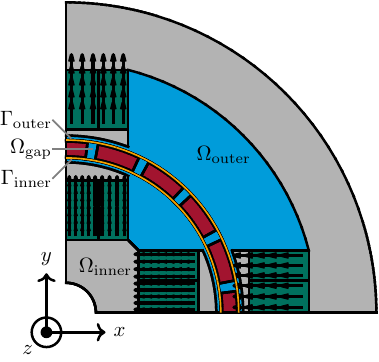}
    \caption{Schematic of a quarter of the cross-section of a co-rotating \ac{PM} assembly.
        Green: magnets (arrows: magnetization direction), gray: iron, red: \acp{AMR}, blue: air. Coupling interfaces are marked in orange}
    \label{fig:initial_geometry}
\end{figure}

To achieve the periodic magnetization and demagnetization, this contribution considers the use of a co-rotating \ac{PM}
assembly as a magnetic field source, as proposed for example in~\citet{Wiesheu_2023aa}.
An example is shown in Fig.~\ref{fig:initial_geometry}: \aclp{PM} are arranged in poles, so that distinct high-field and low-field regions are formed.
Both the inner and the outer part rotate synchronously.
Through this the (stationary) \acp{AMR} are periodically magnetized and demagnetized.
The performance of an \ac{AMR} depends on the characteristics of the magnetic field profile it experiences~\citep{Bjork_2011aa, Trevizoli_2014aa}.
Accordingly, to achieve a good refrigeration performance, the \ac{PM} assembly needs to produce a high-quality field profile.
In pursuit of this goal, \citet{Wiesheu_2023aa} have applied topology and shape optimization in its design process. In their work, the magnetic field source is evaluated based solely on a magnetic model by computing the produced field profile and assessing it heuristically. 
Improving upon this approach, the present contribution proposes to directly couple a model of the heat transport in the \ac{AMR} to the magnetic simulation, thereby eliminating the need for a heuristic assessment of the produced field.

Such a multiphysical coupling has been examined in several works:
\citet{Mira_2014aa} have coupled a 3D magnetostatic simulation with a 1D \ac{AMR} simulation.
In their model, the transient temperature distribution in the \ac{AMR} is directly fed back into the magnetic simulation, so that the latter has to be run once for each time step.
Consequently, they report a rather high computational cost.
In a related, more recent work, \citet{Plait_2022aa} replace the magnetostatic simulation by a reluctance-network model of the magnetic circuit to reduce the computation time.
This is then coupled to a 2D \ac{AMR} simulation. \citet{Fortkamp_2020aa} use an analytic model for a nested Halbach cylinder magnet geometry, which they couple to a 1D \ac{AMR} model including a demagnetization correction.
\citet{Nakashima_2022aa} identify the high computational cost of numerical \ac{AMR} models as an obstacle for their application in system optimization.
To alleviate this, they propose to use lumped models both for the magnetic circuit and the \ac{AMR}.
Similarly, \citet{Teyber_2017aa} develop a coupled model for the topology optimization of the magnetic field source, but use a semi-analytic model for the \ac{AMR} to reduce the computational cost. If a numerical \ac{AMR} model is used, in most contributions its steady-state solution is obtained by computationally heavy time stepping until convergence~\citep[see e.g., ][]{Engelbrecht_2008aa, Silva_2021aa, Kitanovski_2015aa, Trevizoli_2016aa, Tusek_2011aa}.
Engelbrecht et al.~\citep{Engelbrecht_2005aa, Engelbrecht_2005ab} treat the \ac{AMR} as a \ac{BVP} in time, but solve it by an expensive space-time finite difference approach.
\citet{Schroeder_2016aa} use time stepping with some damping.

Our approach allows for efficient freeform optimization of the finite element model of the magnet assembly, with a directly coupled finite volume \ac{AMR} simulation supplying, e.g., the resulting \ac{CP} as an objective function. 
It builds on and extends the magnetostatic model of~\citet{Wiesheu_2024aa} and the \ac{AMR} model of~\citet{Engelbrecht_2008aa}.
To enable a gradient-based optimization, the AMR model is accelerated by applying a shooting method, and derivatives of the \acp{QOI} are computed using an adjoint method.
For this, sufficiently differentiable magnetocaloric material curves are formulated based on the mean-field model, with care taken to ensure thermodynamic consistency. 

The present work is the first part of a two-part contribution.
Here, the focus lies on detailing the proposed multiphysical model, whereas the second part will discuss the application of the optimization in an engineering context.

This paper is structured as follows: Section~\ref{sec:2} introduces the model.
Section~\ref{sec:3} covers its numerical solution, including \ac{IGA}, time integration and the shooting method, as well as the computation of derivatives with the adjoint method.
In Sect.~\ref{sec:4}, the model is tested on the simple geometry shown in Fig.~\ref{fig:initial_geometry} and the benefit of the shooting method is demonstrated.
Further, the correctness of the \ac{QOI} derivatives is shown by comparison to finite differences.
Finally, the merit of the coupled model is demonstrated by optimizing the geometry with respect to the \acl{CP}.

\section{Multiphysics model}\label{sec:2}
\subsection{Magnetic model}
The magnetic behavior of the moving \ac{PM} assembly is modeled using a series of (angle-dependent) magnetostatic simulations~\citep{Kitanovski_2015aa,Griffiths_2013aa}.
Furthermore, it is assumed that the system is sufficiently long and homogeneous in the axial direction, such that a 2D model in the $xy$-plane is sufficient.

Let us denote the computational domain of the magnet assembly by $\Omega=\Omega_\bb{p}$, where $\bb{p}$ are geometric parameters, e.g., radii, widths, or control points if the geometry is given by \ac{NURBS}~\citep{Cottrell_2009aa}.
The number of parameters is denoted by $N_\mr{p}$.
We will suppress the dependence on $\bb{p}$ in the notation whenever possible to aid readability.
The governing equation for magnetostatics formulated in terms of the $z$-component of the magnetic vector potential $A_z(x, y)$ reads~\citep{Salon_1995aa,Jackson_1998aa}
\begin{equation}\label{eq:magnetostatics}
    \nabla\cdot\left(\nu\nabla A_z\right) = \nabla\cdot \bb{H}_\mr{c}^\perp\, ,
\end{equation}
where
$\bb{H}_\mr{c}^\perp = \left(-H_{\mr{c}y},H_{\mr{c}x}\right)^\top$
contains the in-plane components of the magnets' coercivity $\bb{H}_\mr{c}$ and $\nu$ is the magnetic reluctivity.
The magnetic flux density is related to $A_z$ by $\bb{B} = \left(\nicedxdyp{A_z}{y}, -\nicedxdyp{A_z}{x}\right)^\top$, where $\partial_{*}$ is the partial derivative with respect to $*$.
With $B=\abs{\bb{B}}$ the magnetic constitutive law is~\citep{Heise_1994aa,Meeker_2018aa}
\begin{equation}\label{eq:magnetic_material_law}
    \bb{H} = \nu(B, T) \bb{B} - \bb{H}_\mr{c}\,.
\end{equation}
The \ac{MCM} is modeled with a nonlinear reluctivity that also depends on the temperature $T$.
The coercivity is used to model the permanent magnets and is related to the remanence $\bb{B}_\mr{r}$ by $\bb{H}_\mr{c} = \nu(B_\mr{r})\bb{B}_\mr{r}$.
A homogeneous Dirichlet boundary condition $A_z=0$ is set on $\Gamma=\partial\Omega$~\citep{Salon_1995aa}.

To include the movement of the outer and inner rotor, harmonic mortaring~\citep{De-Gersem_2004ad,Egger_2021aa} is used.
For this, $\Omega$ is subdivided into the stationary gap $\Omega_\mr{gap}$ containing the \acp{AMR}, the inner rotor $\Omega_\mr{inner}$ and the outer rotor $\Omega_\mr{outer}$, see Fig.~\ref{fig:initial_geometry}.
The scheme requires that \eqref{eq:magnetostatics} is fulfilled in each subdomain.
On the interfaces $\Gamma_\mr{inner}$ and $\Gamma_\mr{outer}$ between the gap and the inner and outer rotor, respectively, the different domains are coupled by the continuity of $A_z$ and of the tangential magnetic field~\citep{De-Gersem_2004ad,Egger_2021aa}.

\subsection{Magnetic properties of the magnetocaloric material}
\begin{figure}
    \centering
    \includegraphics{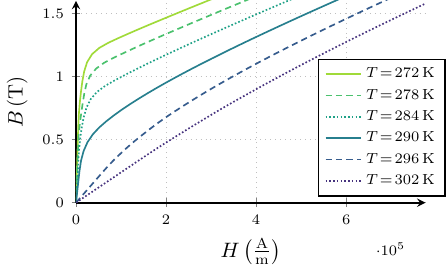}
    \caption{$B(H)$-curve of bulk gadolinium for different temperatures}
    \label{fig:temperature_dependent_HB}
\end{figure}

The \ac{MCM} is ferromagnetic and thus exhibits nonlinear and temperature-dependent magnetic behavior~\citep{Plait_2022aa,Kitanovski_2015aa}.
In this contribution, we consider gadolinium~\citep{Kitanovski_2015aa}.
Its magnetic properties are obtained from isothermal magnetization measurements.
The data is post-processed for use in the simulation, with the demagnetizing field of the measured sample taken into account.
Figure~\ref{fig:temperature_dependent_HB} shows the resulting $B(H)$ curves, where $H=\abs{\bb{H}}$.

These properties are valid for bulk material.
However, this contribution considers the \ac{AMR} to be a packed bed of small gadolinium spheres~\citep{Kitanovski_2015aa}.
Because of its small scale, its microstructure is not resolved, and the \ac{AMR} is instead modeled as a porous composite made of \ac{MCM} and water.
The Voigt model is used as a simple method to estimate a homogenized $B(H)$-curve, which is given by~\citep{Soyarslan_2023aa}\citep[Sect. 7.4.1]{Salon_1995aa}
\begin{equation}
    B_\mr{AMR}(H) = (1-\varepsilon) B_\mr{s}(H) + \varepsilon B_\mr{f}(H) \label{eq:voigt_averaging} \,.
\end{equation}
Here $B_\mr{s}(H)$ and $B_\mr{f}(H)$ denote the material curves of the \ac{MCM} and the fluid.
It can be shown that this homogenization conserves the magnetic energy~\citep{Waki_2006aa}.

The averaging is carried out individually for each given temperature, where the properties of the \ac{MCM} are interpolated linearly for intermediate values.
From $B(H)$ at a given temperature $T$, the inverse relation $H(B)$ can be derived, from which $\nu(B,T)$ is obtained.

\subsection{Active magnetic regenerator model}\label{sec:2.2}
The \ac{AMR} is a solid matrix made of \ac{MCM}, which is perfused by a moving heat-exchange fluid.
Its behavior is governed by heat exchange, the \acl{MCE} and the movement of the fluid.
We assume the temperatures of the solid and fluid to be uniform across the cross-section, respectively, and only model the heat fluxes in the axial direction~\citep{Engelbrecht_2008aa,Kitanovski_2015aa}.
With $L$ the axial length of the \ac{AMR}, the model then consists of two one-dimensional \acp{PDE} defined for $z \in (0, L)$.
The temperature in the solid $T_\mr{s}(z, t)$ is modeled by the transient diffusion equation~\citep{Engelbrecht_2008aa,Kitanovski_2015aa,Esence_2017aa}
\begin{subequations}\label{eq:AMR_system}
    \begin{multline}\label{eq:solid_PDE}
        A_\mr{c} (1- \varepsilon) \rho_\mr{s} c_\mr{s}\left(T_\mr{s}, H\right) \dxdyp{T_\mr{s}\left(z, t\right)}{t} = \\
        A_\mr{c} \dxdyp{}{z}\left(\kappa_\mr{s, eff}\dxdyp{T_\mr{s}\left(z, t\right)}{z}\right) \\
        + q_\mr{MCE}\left(T_\mr{s}, H, H'\right)
        + q_\mr{loss, s}
        + q_\mr{HT} \, ,
    \end{multline}
    whereas the fluid temperature $T_\mr{f}(z, t)$ is governed by the transient convection-diffusion equation
    \begin{multline}\label{eq:fluid_PDE}
        A_\mr{c} \varepsilon \rho_\mr{f} c_\mr{f} \dxdyp{T_\mr{f}\left(z, t\right)}{t} =
        - \dot{V} \rho_\mr{f} \dxdyp{h_\mr{f}\left(T_\mr{f}(z, t)\right)}{z} \\
        + A_\mr{c} \dxdyp{}{z}\left(\kappa_\mr{f, eff}\dxdyp{T_\mr{f}\left(z, t\right)}{z}\right) \\
        + q_\mr{vis}
        + q_\mr{loss, f}
        - q_\mr{HT} \,.
    \end{multline}
\end{subequations}
Both equations are coupled using a lumped porous heat transfer term $q_\mr{HT}(T_\mr{s}, T_\mr{f}, \dot{V}(t))$.
Quantities referring to the solid or the fluid are denoted by the subscripts $\mr{s}$ and $\mr{f}$, respectively.
The cross-section is denoted by $A_\mr{c}$ and $\varepsilon$ is the porosity of the \ac{AMR}.
Further, the densities and effective thermal conductivities are denoted by $\rho_\mr{*}$ and $\kappa_\mr{*, eff}(T_\mr{f}, \dot{V}(t))$ respectively, with $*\in\{\mr{s}, \mr{f}\}$.
The solid and fluid heat capacities are $c_\mr{s}(T, H)$ and $c_\mr{f}(T)$.
Notably, $c_\mr{s}$ depends on the magnetic field $H$.
The magnetic field profile $H(z, t)$ is passed as an input to the model, as is the volumetric flow rate of the fluid $\dot{V}(t)$.
The heat source term $q_\mr{vis}(T_\mr{f}, \dot{V}(t))$ models viscous dissipation, while $q_\mr{loss, *}(T_\mr{*})$ represents the heat loss through the \ac{AMR}'s housing, and $q_\mr{MCE}(T_\mr{s}, H, H')$ 
is a heat source appearing due to the \ac{MCE}~\citep{Engelbrecht_2008aa}.
Here and in the following, a prime denotes a time derivative, and all thermodynamic quantities are given on a mass-specific basis.
The specific enthalpy of the fluid is denoted by $h_\mr{f}(T)$.
With $s(T, H)$ being the entropy of the \ac{MCM}, and introducing the abbreviation $\rholin = A_\mr{c}(1-\varepsilon)\rho_\mr{s}$, the magnetocaloric heat source term is defined as
\begin{equation}
    q_\mr{MCE} = - \rholin T_\mr{s} \dxdyp{s}{H}\dxdyp{H(z, t)}{t} \,.
\end{equation}
It should be noted that the magnetocaloric effect is modeled by the \emph{combination} of $q_\mr{MCE}$ and the heat capacity term~\citep{Engelbrecht_2008aa}.
The values of $q_\mr{HT}$, $q_\mr{vis}$, $\kappa_\mr{*, eff}$ and $q_\mr{loss,*}$ are given by a set of so-called correlations~\citep[see, e.g.,][]{Kitanovski_2015aa,Engelbrecht_2008aa}.
For their detailed description, we refer to~\citet{Balouchev_2026aa} and the supplementary material therein.
In the following, dependences of quantities on $z$, $t$, $H$, $H'$, $T$, $T_\mr{s}$ and $T_\mr{f}$ are omitted where they are clear from context to aid readability.

Fluid leaving the \ac{AMR} on either side is assumed to directly enter either the \ac{CHEX}, which lies on the left at $z_\mr{C}=0$, or the \ac{HHEX}, which lies on the right at $z_\mr{H}=L$.
In this contribution, continuous operation of the system is considered, so the cold volume connected to the \ac{CHEX} is assumed to have reached a stationary temperature.
This is modeled by prescribing a predefined inflow temperature $T_\mr{C}$ to all fluid entering the \ac{AMR} from the \ac{CHEX}.
Similarly, the hot side inflow temperature is fixed to $T_\mr{H}$.
In this way, the system's behavior can be investigated with respect to a target temperature span $\Delta T_\mr{span} = T_\mr{H} - T_\mr{C}$.
Following~\citet{Engelbrecht_2008aa}, it is furthermore assumed that the conductive heat flux through the boundary vanishes in both the solid and the fluid.

To ensure that the system is in its steady state, the periodicity conditions
\begin{equation}\label{eq:ICs}
    \left.\begin{aligned}
        T_\mr{s}(z, 0) & = T_\mr{s}(z, \tau_\mr{p}) \\
        T_\mr{f}(z, 0) & = T_\mr{f}(z, \tau_\mr{p})
    \end{aligned}\right\}
    \quad\text{for all $z$}
\end{equation}
are imposed, where $\tau_\mr{p}$ is the length of a cycle.

\subsection{Magnetocaloric material properties}\label{sec:MCE_data}
\begin{table*}
    \sisetup{round-mode=figures, round-precision=4, round-pad=false}
    \caption{Physical constants used}\label{tab:phys_const}
    \begin{tabularx}{\textwidth}{X|X|X}
        \toprule
        Name                & Symbol       & Value                                                                 \\
        \midrule
        vacuum permeability & $\mu_0$      & $4\pi\times10^{-7}\unit{\tesla\metre\per\ampere}$~\citep{Lide_2005aa} \\
        Boltzmann constant  & $k_\mr{B}$   & $\qty{1.3806505e-23}{\joule\per\kelvin}$~\citep{Lide_2005aa}          \\
        Bohr magneton       & $\mu_\mr{B}$ & $\qty{9.27400949e-24}{\joule\per\tesla}$~\citep{Lide_2005aa}          \\
        Avogadro's number   & $N_\mr{A}$   & $\qty{6.0221415e23}{\per\mole}$~\citep{Lide_2005aa}                   \\
        \botrule
    \end{tabularx}
\end{table*}

\begin{table*}
    \sisetup{}
    \caption{Material properties for gadolinium}\label{tab:mat_const}
    \begin{tabularx}{\textwidth}{X|X|X}
        \toprule
        Name                          & Symbol          & Value                                                                     \\
        \midrule
        density                       & $\rho_\mr{s}$          & $\qty{7.90e3}{\kilogram\per\metre\cubed}$~\citep{Lide_2005aa}               \\
        atomic weight                 & $A_\mr{R}$      & $\qty{157.25}{\gram\per\mole}$~\citep{Lide_2005aa}                        \\
        number of atoms per unit mass & $n$             & $n = N_\mr{A}/A_\mr{R}$                                                             \\
        saturation magnetization      & $m_\mr{s}$      & $m_\mr{s} = n \mr{g}_\mr{L} \mu_\mr{B} J$~\citep{Coey_2010aa}                  \\
        Land\'e factor                  & $\mr{g}_\mr{L}$ & $2$~\citep{Tishin_2003aa}                                                 \\
        Curie temperature             & $T_\mr{Curie}$  & $\qty{293}{\kelvin}$~\citep{Tishin_2003aa}                                \\
        Debye temperature             & $\theta$ & $\qty{169}{\kelvin}$~\citep{Tishin_2003aa}                                \\
        total angular momentum        & $J$             & $3.5$~\citep{Tishin_2003aa}                                               \\
        Sommerfeld constant           & $\gamma$        & $\qty{6.93e-2}{\joule\per\kilogram\kelvin\squared}$~\citep{Tishin_2003aa} \\
        \botrule
    \end{tabularx}
\end{table*}
Several magnetocaloric material properties appear in the model and need to be provided:
the magnetocaloric heat source $q_\mr{MCE}$ contains the field derivative of the entropy,  the solid heat capacity is required, and to calculate the magnetic work input to the system the magnetization $m(T, H)$ and its derivatives are used.
Additionally, as will become evident in Sect.~\ref{sec:3}, several of the derivatives of the enumerated quantities must be supplied.

\subsubsection{Mean-field model}\label{sec:MFT}
To compute the magnetocaloric properties for gadolinium we use the well-established mean-field model~\citep{Coey_2010aa,Tishin_2003aa,Kitanovski_2015aa,Engelbrecht_2008aa}.
It allows the computation of all thermodynamic quantities, and in particular of $m(T,H)$, $c_\mr{s}(T,H)$ and $s(T,H)$, on a grid of temperature and field values $(T_i, H_j)$.
However, interpolating them independently (for use in the simulation) leads to inconsistencies at intermediate points in general, i.e., the Maxwell relation~\citep{Swesty_1996aa, Tishin_2003aa}
\begin{equation}
    \mu_0\dxdyp{m}{T} = \dxdyp{s}{H}
\end{equation}
might not be fulfilled.
More generally, all of the above quantities should be consistent with their relations to derivatives of the governing potential~\citep{Swesty_1996aa}, which we choose as the Gibbs energy $g(T,H)$.
To guarantee this consistency, we compute $g$ explicitly, perform the interpolation on the level of $g$, and formulate all other quantities in terms of derivatives of the interpolant~\citep{Swesty_1996aa}.
By using a sufficiently smooth interpolation scheme, we ensure that continuous derivatives of the needed order exist.
These are then derived analytically from the interpolant's piecewise polynomial representation.

The Gibbs free energy is a thermodynamic potential whose natural variables are $H$ and $T$, and is defined as\footnote{We assume that pressure and volume are constant and therefore ignore their contribution to $g$.}~\citep{Tishin_2003aa}
\begin{equation}\label{eq:gibbs_def}
    g = u - Ts - \mu_0 m H \,,
\end{equation}
where $u(s, m)$ is the internal energy.
The entropy, magnetization, and heat capacity are related to it by~\citep{Tishin_2003aa}
\begin{align}
    s        & = - \dxdyp{g}{T}\,,                            \\
    m        & = -\frac{1}{\mu_0}\dxdyp{g}{H}\quad \text{and} \\
    c_\mr{s} & = -T\ddxdyp{g}{T}\,.
\end{align}
For gadolinium, the entropy $s$, and via Legendre transformation
also $u$ and the Gibbs energy $g(T, H)$, can be separated into three contributions.
These are the magnetic $g_\mr{m}$, lattice $g_\mr{l}$ and electronic $g_\mr{e}$ contributions, so that~\citep{Tishin_2003aa}
\begin{equation}
    g(T,H) = g_\mr{m}(T, H) + g_\mr{l}(T) + g_\mr{e}(T)\,.
\end{equation}
The mean-field theory is used to explicitly determine $g_\mr{m}$ ~\citep{Coey_2010aa}.
Specifically, $u_\mr{m}$ is given by the exchange energy~\citep[Chap.~5.6.3]{Coey_2010aa}
\begin{equation}\label{eq:u_m}
    u_\mr{m} = -\frac{3 J n k_\mr{B} T_\mr{Curie}}{2(J+1)}  \sigma ^{2}\,,
\end{equation}
where the constants are specified in Tab.~\ref{tab:phys_const} and Tab.~\ref{tab:mat_const}.
The normalized magnetization $\sigma = m/m_\mr{s}$ is given implicitly as the solution of a fixed-point problem depending on $T$ and $H$:
with $a=(2J+1)/(2J)$, $b=1/(2J)$ and the Brillouin function $\mathcal{B}_\mr{J}(x)=a\coth\funarg{a x} -b\coth\funarg{b x}$, it reads~\citep{Coey_2010aa}
\begin{equation}
    \begin{aligned}
         & \chi = \frac{\mr{g}_\mr{L}\mu_\mr{0} \mu_\mr{B} JH}{k_\mr{B} T} +\frac{3J}{J+1}\frac{T_\mr{Curie}}{T} \sigma \\
         & \mathcal{B}_\mr{J}\funarg{\chi} = \sigma\,.
    \end{aligned}\label{eq:brillouin_fixpoint}
\end{equation}
For a given $\sigma$, the magnetic contribution to the entropy can be computed by~\citep{Tishin_2003aa}
\begin{equation}\label{eq:s_m}
    s_\mr{m} = n k_\mr{B}\left(
    \ln\funarg{
        \frac
        {\sinh\funarg{a\chi}}
        {\sinh\funarg{b\chi}}
    }
    -\chi\mathcal{B}_\mr{J}\funarg{\chi}
    \right)\,.
\end{equation}
The magnetic Gibbs energy can then be computed from~\eqref{eq:gibbs_def} as
\begin{equation}\label{eq:g_m}
    g_\mr{m} = u_\mr{m} -Ts_\mr{m} -\mu_{0} H\sigma m_\mr{s}\,.
\end{equation}
To determine the lattice contribution $g_\mr{l}$ the Debye model is used~\citep{Gopal_1966aa}.
In this model, the lattice entropy is given by 
\begin{equation}
    \!\!\frac{s_\mr{l}}{3 n k_\mr{B}}\!=\!
    \frac{4T^{3}}{\theta^{3}}\!\int_{0}^{\frac{\theta}{T}}\!\!\frac{x^{3}}{e^{x}-1} \diff x
    -\ln\Bigl(1-e^{-\frac{\theta}{T}}\Bigr)\,,
\end{equation}
and the internal energy is computed by
\begin{equation}
    \frac{u_\mr{l}}{3 n k_\mr{B}} = \frac{3\theta }{8} +\frac{3T^{4}}{\theta^{3}}\int_{0}^{\frac{\theta}{T}}\frac{x^{3}}{e^{x}-1} \diff x\,.
\end{equation}
As the lattice subsystem does not interact with the magnetic field, the lattice Gibbs energy is computed as
\begin{equation}
    g_\mr{l} = u_\mr{l} - Ts_\mr{l}\,.
\end{equation}
The Sommerfeld model provides the electronic contribution, namely~\citep{Gopal_1966aa}
\begin{align}
    c_\mr{e}(T) & = \gamma T\,,                                                      \\
    s_\mr{e}(T) & = \int_0^T \frac{c_\mr{e}(\tilde{T})}{\tilde{T}} \diff \tilde{T} = \gamma T\quad \text{and} \\
    u_\mr{e}(T) & = u_{\mr{e}}(0) + \frac{1}{2}\gamma T^2 \,,
\end{align}
from which the Gibbs energy is computed as
\begin{equation}
    g_\mr{e} = u_\mr{e} - Ts_\mr{e} = u_{\mr{e}}(0) -\frac{1}{2}\gamma T^2\,.
\end{equation}
The constant can safely be ignored in our context.

\subsubsection{Smoothing by Curie temperature distribution}\label{sec:smoothing}
\begin{figure*}
    \centering
    \includegraphics{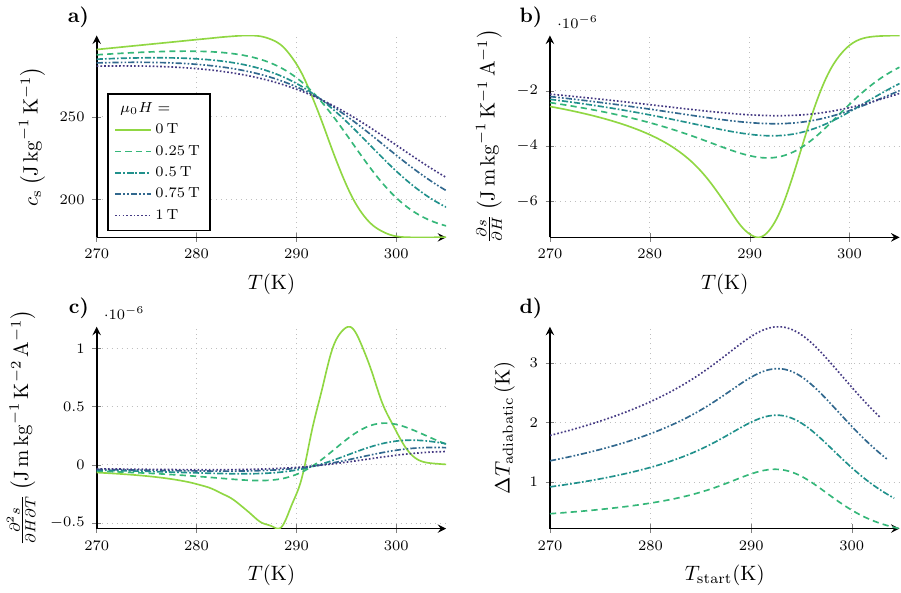}
    \caption{Selection of the magnetocaloric material properties, plotted against $T$ for different $H$:
        \textbf{a)} Heat capacity; \textbf{b)} Entropy field derivative for $q_\mr{MCE}$; \textbf{c)} Temperature derivative of $\nicedxdyp{s}{H}$; \textbf{d)} Temperature change caused by adiabatic magnetization from zero field to different $H$, plotted against starting temperature $T_\mr{start}$
    }
    \label{fig:smooth_MCE_data}
\end{figure*}
At $H = \qty{0}{\ampere\per\metre}$, the mean-field model yields discontinuities in the heat capacity and $\nicedxdyp{s}{H}$ (which appears in $q_\mr{MCE}$).
This is problematic, as we require derivatives of these terms.
However, in certain cases, it can be assumed that the \ac{MCM} has local fluctuations in its Curie temperature which can be modeled macroscopically by averaging the properties of an ensemble of materials with randomly distributed Curie temperatures~\citep{Bahl_2012aa}.
We adopt this assumption, as this naturally smooths the aforementioned discontinuities.
More specifically, a normal distribution centered around the nominal $T_\mr{Curie}$ with a variance of $\mr{Var}=(\qty{3}{\kelvin})^2$ is used.

\subsubsection{Implementation, interpolation and resulting data}\label{sec:impl}
To compute the Gibbs energy $g$ on a grid of points $(T_i, H_j)$ spanning the temperature and magnetic field ranges of interest, Curie temperatures $T_{\mr{Curie},k}$ with $k \in \{1, \dots, N_\mr{C}=10000\}$ are sampled from the aforementioned distribution.
For each sample, the model in Sect.~\ref{sec:MFT} is evaluated at every grid point with $T_\mr{Curie}$ replaced by $T_{\mr{Curie},k}$.
The fixed-point problem~\eqref{eq:brillouin_fixpoint} is solved using \matlab{}'s \texttt{fsolve}.
The resulting values $g_k$ are then averaged, i.e.,
\begin{equation}
    g(T_i, H_j) = \frac{1}{N_\mr{C}}\sum_{k=1}^{N_\mr{C}} g_k(T_i, H_j)\,.
\end{equation}
The tabulated $g$ is interpolated with bivariate splines.
Quintic splines are used because the \ac{AMR} model requires third-order derivatives of $g$, and the splines should therefore be of at least fourth degree. From the resulting piecewise polynomial representation, the derivatives of $g(T, H)$ are computed analytically.

Some examples of the computed properties are shown in Fig.~\ref{fig:smooth_MCE_data}a-c.
It can be seen that the sharp transitions in the heat capacity and entropy derivative (upper row) are smoothed out, as expected.
Additionally, the temperature derivative of $\nicedxdyp{s}{H}$ (on the bottom left), which contains the third derivative of $g$, is plotted to demonstrate its well-behavedness.
Finally, Fig.~\ref{fig:smooth_MCE_data}d shows the temperature change that the material exhibits when magnetized adiabatically from zero field, which is denoted by $\Delta T_\mr{adiabatic}$.
It is derived from $s(T, H)$~\citep{Nielsen_2010aa} and is one of the typical quantities used to characterize the intensity of the \ac{MCE} in a specific material~\citep{Kitanovski_2015aa}.

\subsubsection{Layering}
As can be seen in Fig.~\ref{fig:smooth_MCE_data}d, the magnetocaloric effect is strongest in the vicinity of the (nominal) Curie temperature and weakens when moving away from this value.
However, the temperature range along the \ac{AMR} is usually larger than the width of this peak, so that some part of the \ac{AMR} experiences a diminished \ac{MCE}.
One possibility to counteract this is to introduce a layering of multiple \acp{MCM} with different Curie temperatures along the \ac{AMR}, such that the Curie-temperature profile follows the \ac{AMR}'s temperature gradient.
The present model allows defining \ac{MCM} layers by defining multiple \acp{MCM} and specifying the relative size of the respective layer $L_{\mr{rel}, i}$ along the \ac{AMR}.
To simplify the material modelling, we assume that the properties of each layer can be computed by simply changing the center of the Curie temperature distribution described in Sect.~\ref{sec:smoothing} (similar to~\citet{Engelbrecht_2005aa}, where the properties of the nominal \ac{MCM} are just shifted on the temperature axis).

\subsection{Coupling}\label{sec:coupling}
The two models~\eqref{eq:magnetostatics} and~\eqref{eq:AMR_system} are coupled by feeding the simulated magnetic field into the \ac{AMR} model.
The latter expects a function $H(z, t)$, which describes the temporal change of the magnetic field magnitude along the \ac{AMR}.
To obtain this from the spatial magnetic field distribution $\bb{H}_\beta(x, y)$ computed by the magnetic model~\eqref{eq:magnetostatics}, for each value of the rotation angle $\beta$, the magnetic field is averaged over the cross-section $A_\mr{AMR}$ of a representative \ac{AMR} to yield
\begin{equation}
    \bar{H}(\beta_i) = \frac{\int_{A_\mr{AMR}} \abs{\bb{H}_{\beta_i}(x, y)}\diff A }{\abs{A_\mr{AMR}}} \,.
\end{equation}
Through the angular speed of the rotation $\omega$ the samples for different rotation angles are related to the time by $t_i = \beta_i / \omega$.
It is assumed that there is no axial change in the magnetic field, so $H(z, t_i) = \bar{H}(\beta_i)$.

The magnetic system influences the temperature distribution in the \ac{AMR} through the field profile.
Conversely, the magnetic properties of the \ac{AMR} depend on the \ac{MCM}'s temperature, so that the temperature distribution has an influence on the magnetic fields.
However, as the axial temperature gradient in the \ac{AMR} is oriented out-of-plane, its effect on the magnetic properties cannot be resolved by the 2D magnetic model.
Instead, this coupling direction is treated in an approximate way:
Given an \ac{AMR} solution, the mean temperature is computed by averaging $T_\mr{s}(z, t)$ over space and over one steady-state period.
If the \ac{AMR} is layered, an offset corresponding to the shift in each layer's Curie temperature is added to $T_\mr{s}$ before the averaging to take into account the change in the layer's $B(H, T)$ characteristic.
The resulting effective average temperature $\bar{T}$ is then used to query the magnetic properties referring to the nominal Curie temperature.
With the updated magnetic properties a new solution can be computed. This procedure is repeated until convergence.

\subsection{Quantities of interest}
Typical \acp{QOI} are the cycle-averaged \acf{CP}, denoted by $\cp$, and the \ac{COP}, written $\cop$.
Both are evaluated in the steady state.

The instantaneous value $p_\mr{cool}$ of the \acl{CP} is given by the convective flux over the \ac{CHEX} boundary, i.e.,
\begin{equation}
    p_\mr{cool}(t) = \rho_\mr{f}\dot{V}(t)h_\mr{f}\left(T_\mr{f}(z_\mr{C}, t)\right)\,.
\end{equation}
From this, $\cp$ can be computed by
\begin{equation}\label{eq:QOI_CP}
    \cp = \frac{1}{\tau_\mr{p}}\int_{0}^{\tau_\mr{p}}p_\mr{cool}\diff t \, ,
\end{equation}
i.e., the integral over a period, divided by the cycle length.
The \ac{COP} is the ratio of the produced cooling power to the power input of the machine~\citep{Kitanovski_2015aa}.
In this contribution, the magnetic power~\citep{Engelbrecht_2008aa}
\begin{align}
    p_\mr{mag}(t)  & = \rholin \mu_0\int_0^L H\dxdy{m(T_\mr{s}, H)}{t}\diff z \label{eq:pmag_definition}                           \\
                   & =\rholin \mu_0 \int_0^L H\left(\dxdyp{m}{T}\dxdyp{T_\mr{s}}{t} + \dxdyp{m}{H}\dxdyp{H}{t}\right)\diff z\notag \\
    \intertext{as well as the pumping power}
    p_\mr{pump}(t) & = \int_0^L q_\mr{vis}(T_\mr{f}, \dot{V}(t))\diff z                                                                     \\
    \intertext{are taken into account. In analogy to $\cp$, the cycle-averaged quantities}
    \Pmag          & = \frac{1}{\tau_\mr{p}}\int_{0}^{\tau_\mr{p}}p_\mr{mag}\diff t \label{eq:QOI_Pmag}                            \\
    \intertext{and}
    \Ppump         & = \frac{1}{\tau_\mr{p}}\int_{0}^{\tau_\mr{p}}p_\mr{pump}\diff t                                               \\
    \intertext{are defined, so that the \ac{COP} can be formulated as}
    \cop           & = \frac{\cp}{\Pmag + \Ppump} \label{eq:QOI_COP}\,.
\end{align}

\section{Numerical solution}\label{sec:3}
\subsection{Magnetic model}
The two-dimensional magnetic model governed by~\eqref{eq:magnetostatics} is simulated using \ac{IGA}, a spline-based variant of the finite element method~\citep{Cottrell_2009aa, Buffa_2016aa}, which is well suited for shape optimization~\citep{Wiesheu_2023aa, Wiesheu_2024aa}.
The magnetic vector potential $A_{z, \mr{*}}(x, y)$, where $\mr{*}$ in $\{\mr{inner, outer, gap}\}$, is discretized as
\begin{equation}
	A_{z, \mr{*}}(x, y) = \sum_{i=1}^{N_\mr{*}} \varphi_i(x,y)u_{i, \mr{*}}
\end{equation}
using $N_\mr{*}$ (mapped) B-spline basis functions $\varphi_i(x, y)$ and corresponding coefficients $u_{i, \mr{*}}$.
The interface conditions are enforced weakly using harmonic functions~\citep{Egger_2021aa}.
Using the standard Ritz-Galerkin approach a discrete nonlinear equation system is obtained~\citep{Wiesheu_2024aa}.
This is solved for a series of rotation angles $\beta_i$.
The obtained field distribution samples are averaged and translated into the time domain as explained in Sect.~\ref{sec:coupling} and finally interpolated.
\subsection{Active magnetic regenerator model}
\begin{figure*}
	\centering
	\includegraphics{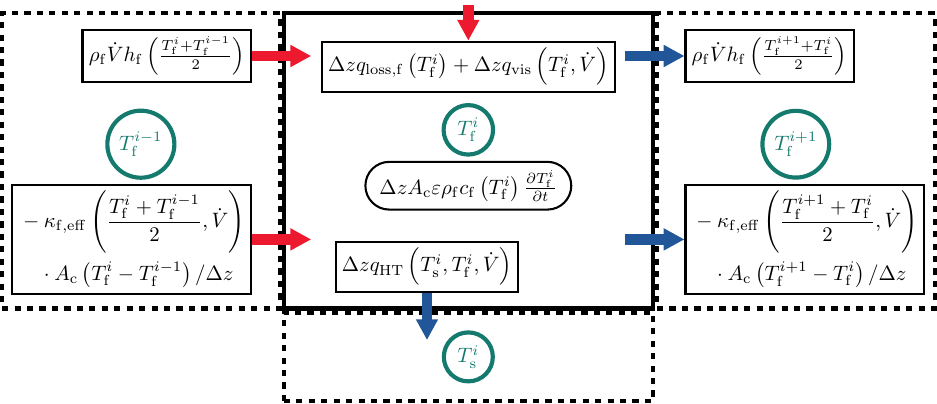}
	\caption{Spatial finite volume discretization scheme, from \citet{Engelbrecht_2008aa}.
		\label{fig:fvm_scheme}
		The discretized heat fluxes into and out of a volume of the fluid domain are shown}
\end{figure*}
To solve the \ac{AMR} model defined by~\eqref{eq:AMR_system}, it is first semi-discretized in space.
Following \citet{Engelbrecht_2008aa}, the domain is subdivided into $N_\mr{z}$ control volumes of equal length $\Delta z = L/N_\mr{z}$.
For each volume, indexed by $i \in \{1,\dots,N_\mr{z}\}$, two \acp{DOF} named $T_\mr{s}^i(t)$ and $T_\mr{f}^i(t)$ are defined, which denote the temperature of the solid and the fluid at the volume's center $z_i$, respectively.
Figure~\ref{fig:fvm_scheme} summarizes the contributions to the heat balance of the $i$-th fluid volume, and the solid volume is treated analogously.
The heat capacity term, as well as the heat sources, are evaluated using the center temperature of each volume.
For the convective and diffusive flux between neighboring volumes, the temperature at the volumes' interface is computed by linearly interpolating their center temperatures\footnote{Here, the convective flux is formulated directly in terms of $h_\mr{f}$, while Engelbrecht expands the derivative in~\eqref{eq:fluid_PDE} to $\nicedxdyp{h_\mr{f}(T_\mr{f})}{z} = c_\mr{f}(T_\mr{f})\nicedxdyp{T_\mr{f}}{z}$ before discretizing. Also, Engelbrecht uses the cell-center temperatures to evaluate $c_\mr{f}$ and $\kappa_\mr{*, eff}$.}.
Similarly, the temperature gradient at the interface is approximated by the difference quotient of the two center temperatures.
At the domain boundaries the conductive flux is set to zero, both in the solid and the fluid, whereas
the convective flux depends on the temperature at the boundary in question, i.e., on $T_\mr{f}(z_\mr{C}, t)$ or $T_\mr{f}(z_\mr{H}, t)$.
During inflow, the temperature is given by the respective inlet temperature, i.e., $T_\mr{C}$ or $T_\mr{H}$, while it is extrapolated linearly from the adjacent two volumes during outflow, i.e.,
\begin{subequations}\label{eq:discrete_fluid_BCs}
	\begin{alignat}{2}
		 & \left.\begin{aligned}
			          & T_\mr{f}(z_\mr{C}, t)= T_\mr{C}                                             \\
			          & T_\mr{f}(z_\mr{H}, t)= -\frac{1}{2}T_\mr{f}^{N_\mr{z}-1} + \frac{3}{2} T_\mr{f}^{N_\mr{z}}
		         \end{aligned}\right\}
		 &                                                                                   & \,\text{if}\,\dot{V} > 0\,, \\
		 & \left.\begin{aligned}
			          & T_\mr{f}(z_\mr{C}, t)= \frac{3}{2}T_\mr{f}^{1} - \frac{1}{2} T_\mr{f}^{2} \\
			          & T_\mr{f}(z_\mr{H}, t)= T_\mr{H}
		         \end{aligned}\right\}
		 &                                                                                   & \,\text{if}\,\dot{V} < 0\,.
	\end{alignat}
	For $\dot{V}(t)=0$ the convective flux is zero.
\end{subequations}

By collecting the solid and fluid \acp{DOF} in a vector given by
\begin{equation}
	\bb{y}(t):=\left(T_\mr{s}^1, \dots, T_\mr{s}^{N_\mr{z}}, T_\mr{f}^1, \dots, T_\mr{f}^{N_\mr{z}}\right)^\top \, ,
\end{equation}
the system of \acp{ODE} resulting from the space discretization can be written as
\begin{equation}\label{eq:ODE_original}
	\dxdy{\bb{y}(t)}{t} = \bb{f}(\bb{y}(t), t)\,.
\end{equation}
In terms of $\bb{y}$, the temporal boundary condition~\eqref{eq:ICs} translates to
\begin{equation}\label{eq:ODE_BC}
	\bb{y}(0) = \bb{y}(\tau_\mr{p})\,.
\end{equation}
We consider the system to be in its steady state if 
\begin{equation}\label{eq:conv_reltol}
    \mr{err}_\mr{conv}:= \max_{j \in \{1, \dots, 2N_\mr{z}\}} \abs*{\frac{y_j(\tau_\mr{p}) - y_j(0)}{y_j(0)}} \leq \mr{tol}
\end{equation}
is fulfilled for a prescribed tolerance $\mr{tol}$.
To accelerate the solver's convergence to the steady state compared to naive time stepping we employ the shooting method~\citep{Aprille_1972aa}.

\subsection{Acceleration of steady-state solution by shooting method}\label{sec:shooting}
We define the solution operator $\bb{F}(t, \bb{y}_0)$ of the \ac{IVP} defined by \eqref{eq:ODE_original} with $\bb{y}(0)=\bb{y}_0$ such that $\bb{F}(t, \bb{y}_0)= \bb{y}(t)$.
The periodic \ac{BVP} given by~\eqref{eq:ODE_original} and~\eqref{eq:ODE_BC} can then be reformulated as the root finding problem
\begin{equation}
	\bb{F}(\tau_\mr{p}, \bb{y}_0) - \bb{y}_0 = 0\,,
\end{equation}
where $\bb{y}_0$ is the unknown.
The shooting method is obtained by applying Newton's method~\citep{Aprille_1972aa}.
Starting from an initial guess $\bb{y}_0^{(0)}$, each subsequent iterate is computed by
\begin{multline}\label{eq:Newton_update}
	\bb{y}_0^{(k+1)} = \left(\dxdyp{\bb{F}(\tau_\mr{p}, \bb{y}_0^{(k)})}{\bb{y}_0}-\bb{I}\right)^{-1}\\
	\left(\dxdyp{\bb{F}(\tau_\mr{p}, \bb{y}_0^{(k)})}{\bb{y}_0}\bb{y}_0^{(k)} - \bb{F}(\tau_\mr{p}, \bb{y}_0^{(k)})\right) \,,
\end{multline}
with $\bb{I}$ being the identity matrix.
The derivative of $\bb{F}$ with respect to the initial value $\bb{y}_0$ is given by the solution $\mathbf{\Phi}(t)$ of the so-called variational equation~\citep{Hairer_2000aa}, i.e.,
\begin{equation}
	\dxdyp{\bb{F}(t, \bb{y}_0^{(k)})}{\bb{y}_0} = \mathbf{\Phi}(t)\,,
\end{equation}
with $\mathbf{\Phi}(t)$ defined by the \ac{IVP}
\begin{equation}
	\begin{aligned}\label{eq:variational_IVP}
		\dxdy{\mathbf{\Phi}(t)}{t} & = \bb{J}_\bb{f}\left(\bb{F}\left(t, \bb{y}_0^{(k)}\right), t\right)\mathbf{\Phi}(t) \\
		\mathbf{\Phi}(0)         & = \bb{I} \, .
	\end{aligned}
\end{equation}
The variational equation contains the Jacobian matrix  
\begin{equation}\label{eq:Jac_definition}
	\bb{J}_\bb{f}(\bb{y}, t) =\dxdyp{\bb{f}(\bb{y}, t)}{\bb{y}}
\end{equation}
of the original \ac{ODE}\footnote{For the Jacobians concrete formulation, see~\citet{Balouchev_2026aa} and the supplementary material therein.}.

In summary, the algorithm is formulated as follows:
\begin{enumerate}
	\item Starting from an initial guess $\bb{y}_0^{(k)}$, the solution trajectory $\bb{F}(t, \bb{y}_0^{(k)})$ is computed for one period by numerically solving the \ac{IVP} given by \eqref{eq:ODE_original} with $\bb{y}(0)=\bb{y}_0^{(k)}$. 
    Here, we use the adaptive solver \texttt{ode15s} from \matlab{}~\citep{Shampine_1997aa}.
	\item With $\bb{F}(t, \bb{y}_0^{(k)})$ known, the \ac{IVP} \eqref{eq:variational_IVP} is solved. We use the same \ac{ODE}-solver as for the original \ac{ODE}~\eqref{eq:ODE_original}.
    Because the time steps taken by the two adaptive  solvers, in general, do not coincide, the numerical approximation to $\bb{F}(t, \bb{y}_0^{(k)})$ is interpolated where necessary.
	\item The solution of the variational equation is then used to compute the updated guess $\bb{y}_0^{(k+1)}$ using~\eqref{eq:Newton_update}.
\end{enumerate}
Convergence is checked between the first and second step.

\subsection{Gradient computation}
To enable a gradient-based optimization of the permanent magnet assembly, the \acp{QOI} computed by the AMR simulation have to be differentiated with respect to the geometric parameters~$\bb{p}$.
The \acp{QOI} depend on $\bb{p}$ through the solution of the \ac{AMR} simulation, whose $\bb{p}$-dependence is ultimately due to the influence of the magnetic field on~\eqref{eq:AMR_system}.
To make the meaning of each derivative term clear in the following, we explicitly specify the dependences of each involved quantity.
The independent variables are $z$, $t$ and $\bb{p}$. 
We write the magnetic profile as $H(z, t,\bb{p})$ and its time derivative as $H'(z, t,\bb{p})$.
The solution is considered to be $\bb{y}=\bb{y}(t, \bb{p})$ and with $\dot{V}=\dot{V}(t)$ we write the right-hand side of~\eqref{eq:ODE_original} as $\bb{f}(\bb{y}, H, H', \dot{V})$. 
Its total $\bb{p}$-derivative is
\begin{equation}
	\dxdy{\bb{f}}{\bb{p}} = \dxdyp{\bb{f}}{\bb{y}}\dxdy{\bb{y}}{\bb{p}}
	+\dxdyp{\bb{f}}{H}\dxdy{H}{\bb{p}}
	+\dxdyp{\bb{f}}{H'}\dxdy{H'}{\bb{p}}
\end{equation} 
and for ease of notation we define
\begin{equation}
		\dxdypara{\bb{f}}{\bb{p}} = \dxdyp{\bb{f}}{H}\dxdy{H}{\bb{p}}
	+\dxdyp{\bb{f}}{H'}\dxdy{H'}{\bb{p}}
\end{equation}
to refer to the \enquote{direct} $\bb{p}$-dependence, which is due to the magnetic field but not the solution.
We call this the \enquote{partial parameter derivative} and use this notation analogously for other quantities. 
Specifically, the field dependence of $\bb{f}$ is due to the heat source term $q_\mr{MCE}$ and the solid heat capacity $c_\mr{s}$. 
Their partial parameter derivatives are
\begin{align}
	\!\!\dxdypara{q_\mr{MCE}}{\bb{p}}\! & =\! -\rholin T_\mr{s}
	\left(\ddxdyp{s}{H}\dxdy{H}{\bb{p}}H'+ \dxdyp{s}{H}\dxdy{H'}{\bb{p}} \right)\!\!\label{eq:q_mce_dp} \\
	\shortintertext{and}
	\dxdypara{c_\mr{s}}{\bb{p}}         & = \dxdyp{c_\mr{s}}{H}\dxdy{H}{\bb{p}} \, ,\label{eq:c_s_dp}
\end{align}
where the chain rule and the product rule have been applied. 
The magnetic simulation provides the derivatives $\nicedxdyp{\bar{H}_i}{\bb{p}}$ of the samples $\bar{H}_i=\bar{H}(\beta_i,\bb{p}, \bar{T}(\bb{p}))$ (see Sect.~\ref{sec:coupling}) using the adjoint method~\citep{Wiesheu_2024aa}.
They are used to approximate $\nicedxdy{H}{\bb{p}}$ and $\nicedxdy{H'}{\bb{p}}$ by neglecting the dependence of $\bar{H}$ on the effective average temperature $\bar{T}$.
After taking into account the finite volume discretization, $\nicedxdypara{\bb{f}(\bb{y}, H, H', \dot{V})}{\bb{p}}$ can be computed.

We consider the number of parameters $N_\mr{p}$ to be (potentially) large, and assume that there are only a few \acp{QOI}.
The adjoint method (for \acp{ODE}) is used to compute the \ac{QOI} derivatives, as it is more efficient than forward sensitivity analysis in such a setting~\citep{Cao_2003aa}.
In the following, we formulate the method for the \ac{AMR} model~\citep{Sarpe_2024ae, Cao_2003aa}.

Let us assume that the \ac{QOI}, denoted by $\mathcal{J}$ below, can be written as the integral of an instantaneous value $j$, i.e.,
\begin{equation}\label{eq:adjoint_QOI}
	\mathcal{J} = \int_{0}^{\tau_\mr{p}} j(\bb{y}, \bb{y}', H, H', \dot{V}) \diff t \,.
\end{equation}
Notably, $j$ depends on $\bb{p}$ through the solution and the magnetic field, and $j$ is periodic whenever the solution is periodic.
As an example, $\cp$, defined in \eqref{eq:QOI_CP}, can be written as
\begin{equation}
	\cp = \int_{0}^{\tau_\mr{p}}\frac{1}{\tau_\mr{p}}p_\mr{cool}\diff t\,.
\end{equation}
The average magnetic and pumping powers can be rewritten analogously.
Finally, from their derivatives, the gradient of the \ac{COP} follows directly from the quotient rule.

The derivative of $\mathcal{J}$ is given by the sensitivity equation
\begin{equation}\label{eq:sensitivity_equation}
	\dxdy{\mathcal{J}}{\bb{p}}
	= \int_{0}^{\tau_\mr{p}}
	\dxdypara{j}{\bb{p}}
	- \adj(t)\dxdypara{\bb{f}}{\bb{p}}\diff t\,,
\end{equation}
where $\adj(t)$ is the solution of the adjoint \ac{ODE}
\begin{equation}\label{eq:adjoint_ODE}
	\dxdy{\adj}{t} = \dxdyp{j}{\bb{y}}
	-\dxdy{}{t}\left(\dxdyp{j}{\bb{y}'}\right)
	-\adj\bb{J}_\bb{f} \,.
\end{equation}
Both are formulated with respect to the steady-state solution of the original \ac{ODE}.
Compared to the formulation given in~\citet{Cao_2003aa} an additional term is introduced, since one of the considered \acp{QOI} depends on the solution's time derivative $\bb{y}'$.
Additionally, because the original problem is time periodic, the periodicity condition
\begin{equation}\label{eq:adjoint_BC}
	\adj(0) = \adj(\tau_\mr{p})
\end{equation}
has to be imposed on the adjoint \ac{ODE}~\citep{Sarpe_2024ae}.
The resulting \ac{BVP} is solved again using a shooting loop, in which, however, the time integration is performed backwards, and where the corresponding variational problem reads
\begin{equation}
	\begin{aligned}\label{eq:adjoint_sensitivity}
		\dxdy{\bb{\Phi}_\mr{adj}(t)}{t} & = -\bb{J}_\bb{f}^\top(\bb{y}, t)\bb{\Phi}_\mr{adj}(t) \\
		\bb{\Phi}_\mr{adj}(\tau_\mr{p}) & = \bb{I} \,.
	\end{aligned}
\end{equation}
Similar to before, its solution yields the derivative of the adjoint solution with respect to its terminal value $\adj(\tau_\mr{p})$.
The shooting update is analogous to~\eqref{eq:Newton_update}.

It remains to formulate explicitly the derivatives of $p_\mr{cool}$, $p_\mr{mag}$ and $p_\mr{pump}$ appearing in~\eqref{eq:sensitivity_equation} and~\eqref{eq:adjoint_ODE}.
Only $p_\mr{mag}$ depends \enquote{directly} on $\bb{p}$. Applying the chain and product rules to the rectangle rule approximation of~\eqref{eq:pmag_definition} yields
\begin{multline}
	\dxdypara{p_\mr{mag}}{\bb{p}} =  \rholin \mu_0 \Delta z\sum_{i=1}^{N_\mr{z}}\biggl(
	\dxdy{H}{\bb{p}}\dxdyp{m}{T}\dxdyp{T_\mr{s}^i}{t} \\
	+ \dxdy{H}{\bb{p}}\dxdyp{m}{H}H'
	+ H\ddxdydzp{m}{T}{H}\dxdy{H}{\bb{p}}\dxdyp{T_\mr{s}^i}{t} \\
	+ H\ddxdyp{m}{H}\dxdy{H}{\bb{p}}H'
	+ H\dxdyp{m}{H}\dxdy{H'}{\bb{p}}\biggr)\,,
\end{multline}
where, implicitly, $H$ and $H'$ are evaluated at $z_i$, and all material properties are evaluated at $T_\mr{s}^i$.
The right-hand side of~\eqref{eq:adjoint_ODE} contains the derivatives with respect to $\bb{y}$ and $\bb{y}'$.
For $p_\mr{mag}$, calculations yield
\begin{equation}
	\dxdyp{p_\mr{mag}}{T_\mr{s}^i} - \dxdy{}{t}\dxdyp{p_\mr{mag}}{(T_\mr{s}^i)'} =
	- \rholin\mu_0\Delta z H'\dxdyp{m}{T}
\end{equation}
for the solid \acp{DOF}, whereas $p_\mr{mag}$ does not depend on the fluid \acp{DOF}.
The other two powers depend on $\bb{y}$, but not on $\bb{y}'$.
Specifically, $p_\mr{pump}$ depends on the fluid \acp{DOF} (but not on the solid \acp{DOF}), and for $i \in \{1,\dots,N_\mr{z}\}$ the derivative with respect to $T_\mr{f}^i$ reads
\begin{equation}
	\dxdyp{p_\mr{pump}}{T_\mr{f}^i} = \Delta z \dxdyp{q_\mr{vis}(T_\mr{f}^i, \dot{V}(t))}{T}\,.
\end{equation}
For $p_\mr{cool}$, the derivative depends on how the temperature at the boundary is set, i.e.,
\begin{equation}
	\dxdyp{p_\mr{cool}}{T_\mr{f}^i} = \rho_\mr{f}\dot{V}(t)\dxdyp{h_\mr{f}(T_\mr{f}(z_\mr{C}, t))}{T}\dxdyp{T_\mr{f}(z_\mr{C},t)}{T_\mr{f}^i}\,.
\end{equation}
When the fluid flows in at the cold end, the boundary temperature is fixed to $T_\mr{C}$, so the derivative vanishes.
During outflow, $T_\mr{f}(z_\mr{C},t)$ is given by~\eqref{eq:discrete_fluid_BCs}.

Multiple \acp{QOI} can be handled straightforwardly, and some computations can be reused, e.g., the derivative matrix $\bb{\Phi}_\mr{adj}(0)$.

\section{Numerical experiments}\label{sec:4}
First, a sanity check concerning the thermodynamic consistency of the \ac{AMR} simulation is performed by comparing the results of different methods for computing the total heat added to the \ac{MCM}.
Next, the speed-up achieved by applying the shooting method is demonstrated by comparing it with the time stepping approach.
Then, the \ac{QOI} parameter derivatives are verified through comparison with finite difference approximations.
Finally, the coupled simulation is used to optimize the example geometry shown in Fig.~\ref{fig:initial_geometry} with respect to the produced \acl{CP}, with a focus on the air gap height of the machine. It is shown that the proposed approach qualitatively reproduces results from~\citet{Fortkamp_2020aa}.

As the geometry exhibits $90^\circ$ anti-periodic symmetry, it is sufficient to simulate and plot only one quarter of it.
The machine is parametrized by $7$ parameters:
most importantly, the air gap height $h_\mr{gap}$ can change by increasing the inner radius of the outer rotor, while the inner rotor stays fixed.
Furthermore, the side magnets on the inner and outer poles can be tapered (by changing the widths $w_\mr{i}$ and $w_\mr{o}$), and their magnetization direction ($\psi_\mr{i}$ and $\psi_\mr{o}$) can be adjusted.
In each case, a single parameter is used for both the north and the south pole shown in Fig.~\ref{fig:initial_geometry}.
Lastly, the widths of the inner and outer iron bridges ($d_\mr{i}$ and $d_\mr{o}$) closing the circuit can be modified.

To compute the magnetic field profile that is passed to the \ac{AMR} simulation, $31$ rotation angles $\beta_i$ covering a rotation by $45^\circ$ are simulated.
This produces the first half period of the field profile, while the other half is inferred by symmetry.

\begin{figure}
    \centering
    \includegraphics{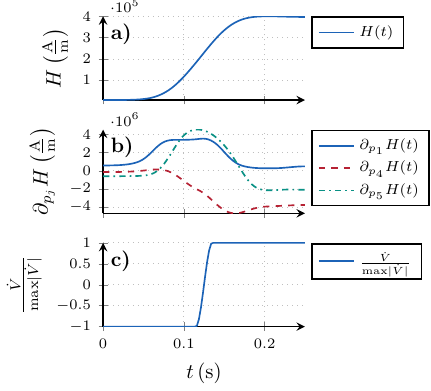}
    \caption{Profiles used in the \ac{AMR} studies: \textbf{a)} Magnetic field; \textbf{b)} Three example parameter derivatives of $H$; \textbf{c)} Normalized fluid flow profile}
    \label{fig:example_profile}
\end{figure}%
The field profile of the geometry from Fig.~\ref{fig:initial_geometry} and its derivatives are used in the following as example inputs for the numerical studies.
Figure~\ref{fig:example_profile}a shows the field profile and Fig.~\ref{fig:example_profile}b plots a few of its derivatives (for the first half of the period).
Additionally, Fig.~\ref{fig:example_profile}c shows the step-like fluid pumping profile used in the studies, where it is assumed that $\qty{20}{\milli\second}$ are needed to switch the flow direction.
The magnitude of the flow is set according to the utilization factor
\begin{equation}
    U = \frac{\bar{c}_\mr{f} \rho_\mr{f} \int_{t_{\mr{hb}, 0}}^{t_{\mr{hb}, 1}}\dot{V}(t)\diff t}{\bar{c}_\mr{s} \rho_\mr{s} (1-\varepsilon) A_\mr{c} L}\, ,
\end{equation}
with $t_{\mr{hb}, 0}$ and $t_{\mr{hb}, 1}$ the start and end time of the hot blow.
The utilization is the ratio of the thermal mass of the fluid pumped out of the \ac{AMR} during the hot blow, to the total thermal mass of the \ac{MCM}. The heat capacities $\bar{c}_\mr{s}$ and $\bar{c}_\mr{f}$ are the average values over $T=\qty{275.15}{\kelvin}$ to $T=\qty{300.15}{\kelvin}$ and $\mu_0H=\qty{0}{\tesla}$ to $\mu_0H=\qty{1.5}{\tesla}$.
Finally, Tab.~\ref{tab:AMR_parameters} enumerates the values used for the rest of the \ac{AMR}'s parameters\footnote{For the parameters used in the computation of $q_\mr{HT}$, $q_\mr{vis}$, $\kappa_\mr{*, eff}$ and $q_\mr{loss,*}$ and for the properties of the fluid we refer to~\citet{Balouchev_2026aa} and the supplementary material therein.}. 
\begin{table}
    \sisetup{per-mode=fraction}
    \caption{Parameters of the \ac{AMR}}\label{tab:AMR_parameters}
    \begin{tabularx}{0.45\textwidth}{X|l|l}
        \toprule
        Name                              & Symbol              & Value                                         \\
        \midrule
        Period                            & $\tau_\mr{p}$       & $\qty{0.5}{\second}$                          \\
        Length                            & $L$                 & $\qty{70}{\milli\metre}$                      \\
        Porosity                          & $\varepsilon$       & $\qty{38.811}{\percent}$                      \\
        Cross-section                     & $A_\mr{c}$          & $\qty{608}{\square\milli\metre}$              \\
        \ac{HHEX} temperature             & $T_\mr{H}$          & $\qty{300.15}{\kelvin}$                       \\
        \ac{CHEX} temperature             & $T_\mr{C}$          & $\qty{275.15}{\kelvin}$                       \\
        Layer fractions                   & $L_{\mr{rel}, i}$   & $(\qty{50}{\percent}, \qty{50}{\percent})$    \\
        Layer Curie temperatures          & $T_{\mr{Curie}, i}$ & $(\qty{284}{\kelvin}, \qty{293}{\kelvin})$    \\
        \botrule
    \end{tabularx}
\end{table}%

\subsection{Verification of the \ac{AMR} simulation}
As a sanity check for the \ac{AMR} model, the test described in \citet{Kitanovski_2015aa} and \citet{Engelbrecht_2005ab} is performed.
Using the numerical solution, the total amount of heat added to the \ac{MCM} is computed for one steady-state cycle using~\citep{Engelbrecht_2005ab}
\begin{multline}\label{eq:TdS_integral}
    Q_\mr{MCM} = \int_0^L \rholin
    \int_{0}^{\tau_\mr{p}} T_\mr{s} \dxdy{s\left(T_\mr{s}, H\right)}{t}\diff t \diff z\,.
\end{multline}
Furthermore, all heat fluxes into the system as a whole are summed up as
\begin{multline}
    Q_\mr{AMR} =\int_{0}^{\tau_\mr{p}}\int_0^L q_\mr{vis} + q_\mr{loss, f} + q_\mr{loss, s} \diff z \diff t \\
    +\int_{0}^{\tau_\mr{p}} p_\mr{cool}(t)-
    \rho_\mr{f}\dot{V}(t)h_\mr{f}\left(T_\mr{f}(z_\mr{H}, t)\right)\diff t\,.
\end{multline} 
\citet{Engelbrecht_2005ab} identifies the agreement of $Q_\mr{MCM}$ and $Q_\mr{AMR}$ as a necessary condition for the model to be considered thermodynamically consistent.
\begin{figure}
    \centering
    \includegraphics{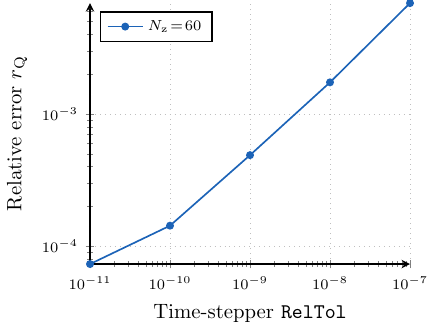}
    \caption{Relative discrepancy between $Q_\mr{AMR}$ and $Q_\mr{MCM}$ against \texttt{RelTol} of the adaptive time stepper}
    \label{fig:TdS_verification}
\end{figure}
In Fig.~\ref{fig:TdS_verification}, the relative error
\begin{equation}
    r_\mr{Q}=\frac{\abs{Q_\mr{AMR} - Q_\mr{MCM}}}{\abs{{Q_\mr{MCM}}}}
\end{equation}
is plotted for different relative error tolerance values (denoted by \texttt{RelTol}) of the adaptive time stepper, a utilization value of $U=0.4$ and a spatial resolution of $N_\mr{z}=60$. The \texttt{RelTol} acts as a proxy for the temporal resolution.
Good agreement between $Q_\mr{AMR}$ and $Q_\mr{MCM}$ is achieved as long as the \texttt{RelTol} is sufficiently low.
This is expected, as the temporal resolution dictates how well the integrand in~\eqref{eq:TdS_integral} is represented by the combination of $c_\mr{s}$ and $q_\mr{MCE}$, which are related to the partial derivatives of $s$~\citep{Engelbrecht_2008aa}.
Note that an adequate construction of the magnetocaloric property data (see Sect.~\ref{sec:MCE_data}) is necessary for such good agreement.

\subsection{Comparison of time stepping with shooting method}
\begin{figure}
    \centering
    \includegraphics{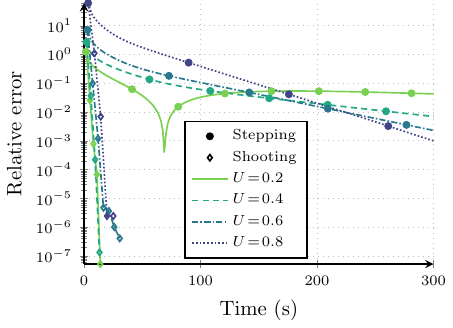}
    \caption{Convergence of time stepping scheme (denoted by \enquote{Stepping}) and shooting method (\enquote{Shooting}) for different utilizations (colors).
        The relative error to the steady-state cooling power is shown.
        Markers correspond to one iteration for shooting or $30$ simulated \ac{AMR} periods for time stepping}
    \label{fig:transient_slow_convergence}
\end{figure}
The advantage of employing the shooting method is demonstrated by comparing its wall-clock time with that of the time stepping approach, where the \ac{AMR} simulation is started from a linear temperature profile and subsequent operation cycles are computed until convergence is achieved.
Figure~\ref{fig:transient_slow_convergence} shows the relative error of the cooling power plotted against wall-clock time for time stepping and shooting at different utilization values.
The error is computed in relation to the steady-state solution as computed by shooting with $\mr{err}_\mr{conv} \leq 10^{-10}$.
The computation times are measured on a laptop with an \texttt{Intel Core i7-13700H} CPU using \matlab{} R2024b.
Clearly, shooting outperforms the time stepping approach in every case, with the time savings increasing as utilization decreases.

\subsection{Finite difference verification of derivatives}
\begin{figure}
    \centering
    \includegraphics{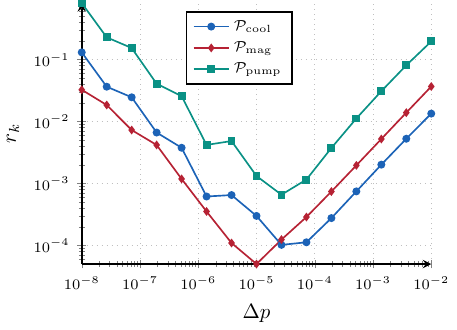}
    \caption{Relative error of the finite difference gradient of $\cp$, $\Pmag$ and $\Ppump$ for different $\Delta p$ with respect to the adjoint solution}
    \label{fig:smile_curves}
\end{figure}
To verify the gradient of $\mathcal{J}_k$ computed with the adjoint method, denoted by $\nabla\mathcal{J}_k$, we compare it to the value $\tilde{\nabla}\mathcal{J}_k$ obtained by finite differences.
We define their relative error as
\begin{equation}
    r_k = \frac{\lVert\tilde{\nabla} \mathcal{J}_k-\nabla \mathcal{J}_k\rVert}{\lVert\nabla \mathcal{J}_k\rVert}
\end{equation}
and plot it in Fig.~\ref{fig:smile_curves} for the \acp{QOI} $\cp$, $\Pmag$ and $\Ppump$ and different finite-difference step sizes $\Delta p$.
The curves exhibit the usual smile-shaped behavior of finite differences where the numerical errors of the \ac{QOI} evaluations appearing in the numerator dominate for small (roughly $\Delta p \lesssim 10^{-5}$) step sizes~\citep{Hairer_2000aa}.
For intermediate values of the step size, excellent agreement with the adjoint result is reached.
\subsection{Optimization of the air gap height of a \acl{PM} assembly}\label{sec:experiment}
The viability of the multiphysical model including derivatives is demonstrated by optimizing the geometry shown in Fig.~\ref{fig:initial_geometry} with respect to the produced cooling power.
The experiment is inspired by the study shown in~\citet[Sect.~3.2]{Fortkamp_2020aa}: There, the authors vary the air gap height of a magnet assembly consisting of two nested Halbach cylinders, and investigate its influence on the cooling power.
This is done for multiple utilization values, and each of the corresponding curves has its maximum at a different air gap height, with a different \ac{CP} value.
In the following, multiple optimization runs are started with different utilization settings, and the optimizer is allowed to adjust the air gap height of the example geometry.
For each utilization, the optimal air gap height and cooling power found by the optimizer should coincide with the maximum of the underlying relationship between \ac{CP} and air gap height.
The optimal values are plotted for increasing utilization, and it is investigated whether the hump-shaped relationship, observable for example when tracing the maxima of the curves in Fig.~10 of~\citet{Fortkamp_2020aa}, can be reproduced.

Starting each run from the initial state shown in Fig.~\ref{fig:initial_geometry}, the geometry is optimized with different settings for $U$\footnote{To account for the change in the cross-section of the \ac{AMR} induced by the change in air gap height, the terms $q_\mr{loss, s}$ and $q_\mr{loss, f}$ are neglected.
In this way, all \acp{QOI} become linear in $A_\mr{c}$, so that the corresponding derivative can be added easily.}.
To economize on computation time, in each optimizer iteration the effective average temperature $\bar{T}$ of the preceding iteration is used (see Sect.~\ref{sec:coupling}) to determine the magnetic properties of the \ac{AMR}.
The initial guess used is $\bar{T}=(T_\mr{H}+T_\mr{C})/2$.
\begin{figure}
    \centering
    \includegraphics{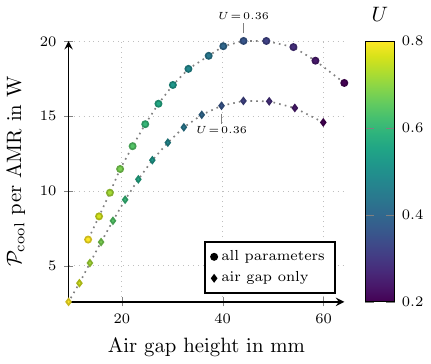}
    \caption{Cooling power and air gap height of the optimized geometry for different utilization values (marked by the color).
        Diamonds mark results of~\eqref{eq:only_air_gap}, whereas circles mark results of~\eqref{eq:all_params}}
    \label{fig:fortkamp_curve}
\end{figure}
\begin{figure}
    \centering
    \includegraphics{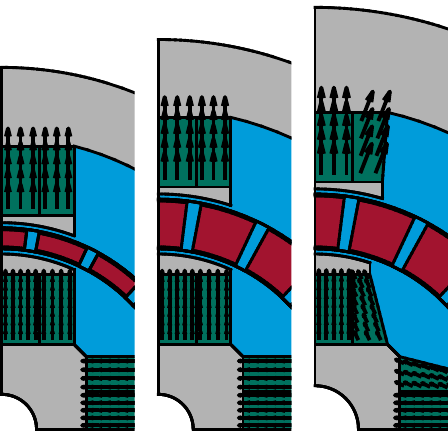}
    \caption{Comparison between initial geometry (left) and the optimized geometries (center: result of~\eqref{eq:only_air_gap}, right: result of~\eqref{eq:all_params}) for $U=0.36$}
    \label{fig:geometry_comparison}
\end{figure}

First, the optimization is restricted to the air gap height only, while the other parameters described at the beginning of this section stay fixed, i.e.,
\begin{equation}
    \begin{aligned}
         & \max_{\bb{p}_1}\,  \cp   \\
         & \text{s.t.} \quad \bb{0} \leq \bb{p}_1 \leq \bb{1}\,,
    \end{aligned}\label{eq:only_air_gap}
\end{equation}
with $\bb{p}_1 = (h_\mr{gap})^\top $.
Parameters are normalized to their prescribed minimum and maximum values.
The diamond markers in Fig.~\ref{fig:fortkamp_curve} show the \acl{CP} and air gap height for the final geometry of each run.
As in~\citet{Fortkamp_2020aa}, the optimal air gap height decreases with increasing utilization, while the achieved cooling power first increases up to a maximum value, and then decreases.

To demonstrate a more interesting optimization case, the optimizer is now allowed to change the whole set of parameters, i.e.,
\begin{equation}
    \begin{aligned}
         & \max_{\bb{p}_2}\,  \cp   \\
         & \text{s.t.} \quad \bb{0} \leq \bb{p}_2 \leq \bb{1}\,,
    \end{aligned}\label{eq:all_params}
\end{equation}
with $\bb{p}_2 = (h_\mr{gap}, w_\mr{i}, w_\mr{o},\psi_\mr{i}, \psi_\mr{o}, d_\mr{i}, d_\mr{o})^\top$.
The result of this second set of runs is plotted with circles in Fig.~\ref{fig:fortkamp_curve}, where it can be seen that the optimizer was able to improve the cooling power significantly.
Notably, since the parameters were chosen such that the magnet size can only decrease, the improvement was achieved without increasing the magnet mass.
Figure~\ref{fig:geometry_comparison} shows how the geometry has changed.
The initial geometry is plotted on the left, the middle shows the final geometry of~\eqref{eq:only_air_gap}, while the result of~\eqref{eq:all_params} is shown on the right.
Both are for $U=0.36$, the utilization value which leads to the overall highest cooling power.

\section{Conclusion and further work}\label{sec:5}
In this work, a multiphysical model for magnetocaloric cooling assemblies was developed.
A two-dimensional magnetostatic model of the permanent magnet geometry was coupled to a one-dimensional steady-state simulation of an \ac{AMR} by providing the computed magnetic field profile as input to the latter.
Most notably, the model is suitable for gradient-based optimization of the magnet geometry due to its efficient solution of the periodic problem and its capability to compute gradients of the \acp{QOI} at low computational cost.
Sufficiently smooth and thermodynamically consistent magnetocaloric material properties are obtained through a mean-field theory model and smooth interpolation of the governing potential.
The effectiveness of the model for multiphysical optimization was demonstrated by a computational study of the air gap height.

The optimizer increased the cooling power while slightly reducing the magnet mass, but at the expense of a larger amount of \ac{MCM}. Since both materials may be costly, this trade-off naturally motivates a multi-objective optimization that also accounts for total cost. A more comprehensive investigation of this and other aspects of permanent magnet assembly optimization is deferred to the second part of this paper. 

Finally, further model development could address the \ac{AMR} permeability's temperature dependence by using the distribution of the steady-state temperature instead of its effective mean to update the material properties in the magnetic simulation.

\backmatter
\bmhead{Code availability}
The complete source code of the coupled optimization is published in~\citet{Balouchev_2026aa}.
Besides the scripts that produce all presented results, it includes the code that generates the magnetocaloric material data, as well as the raw data and the post-processing script for the $B(H)$ curves.  

\section*{Declarations}

\bmhead{Funding}
This work was supported by the Graduate School CE within the Centre for Computational Engineering at Technische Universit\"at Darmstadt, LOEWE project 1450/23-04 via the Hessian Ministry of Science and Art and the Hessen-Agentur and the joint DFG/FWF Collaborative Research Centre CREATOR (CRC -- TRR361/F90) at TU Darmstadt, TU Graz and JKU Linz.

\bibliography{references}

\end{document}